\documentclass[sigconf,nonacm]{acmart}

\pdfoutput=1

\usepackage{float}
\usepackage{pifont}
\usepackage{tabularx}
\usepackage{subcaption}
\usepackage{siunitx}

\setcopyright{none}
\acmDOI{}
\acmISBN{}
\acmConference{}{}{}
\acmYear{}
\copyrightyear{}

\renewcommand\footnotetextcopyrightpermission[1]{}

\begin{document}

\title{SPL: Secure Passive Localization from Timed Ranging Exchanges}

\author{Jason Veara}
\affiliation{%
  \institution{Northeastern University}
  \city{Boston, MA}
  \country{USA}}
\email{veara.j@northeastern.edu}

\author{Maryam Motallebighomi}
\affiliation{%
  \institution{Northeastern University}
  \city{Boston, MA}
  \country{USA}}
\email{motallebighomi.ma@northeastern.edu}

\author{Aanjhan Ranganathan}
\affiliation{%
  \institution{Northeastern University}
  \city{Boston, MA}
  \country{USA}}
\email{aanjhan.ranganathan@northeastern.edu}

\begin{abstract}
Broadcast positioning like Global Navigation Satellite Systems (GNSS) lets an unbounded number of receivers localize passively, but its signals are unauthenticated and trivially spoofed. 
Secure time-of-flight-based two-way ranging restores integrity at the cost of forcing every user to transmit, breaking both scalability and covertness, and no existing approach resolves this tension without fixed infrastructure.
In this paper, we show that this tension is an artifact of \textit{who} participates, not of ranging itself, and present SPL (Secure Passive Localization), a protocol in which security comes from authenticated two-way ranging yet the receivers never transmit, recovering GNSS-style passivity without giving up the spoofing and relay resistance of the underlying ranging. 
Concretely, a small set of authenticated active anchors run a Mutual Multi-Party Group Distance Bounding (MMP-GDB) exchange, and an unbounded population of passive observers recover their own position via time-difference-of-arrival on the overheard messages of that exchange. 
Cryptographic assurance and hardware trust are concentrated in the anchors; observers localize themselves passively and require no system-wide time synchronization. 
We analyze the protocol against spoofing, replay, and relay adversaries, as well as an anchor that has been fully compromised.
Furthermore, we evaluate in simulation how well the observer's consistency check detects attacker-induced delays: under 1.2\,ns timing noise, a 10\,ns delay on a single message is detected with probability 0.99 at a false-alarm rate below 1\%.
We implement SPL end-to-end on Qorvo DWM3000 UWB hardware and show that, in benign line-of-sight operation, passive observers self-localize to a mean error of 0.070--0.826\,m within the anchor formation.
\end{abstract}

\maketitle

\section{Introduction}
One of the defining strengths of Global Navigation Satellite Systems (GNSS) is that an unbounded number of receivers can localize \textit{passively}, without revealing their presence.
 However, broadcast signals leave receivers unable to verify where the signal was generated, and even cryptographically authenticated civilian GNSS remains vulnerable to relay and spoofing attacks~\cite{motallebighomiLocationindependentGNSSRelay2023,sathayeSemperFiAntispoofingGPS2022,ceccatoSpatialGNSSSpoofing2020,balamuruganSurveyUAVNavigation2016}. 
 The obvious fix, secure two-way ranging, forces every user to transmit and breaks both scalability and covertness~\cite{ranganathanAreWeReally2017}; surveyed-anchor schemes such as S-TDoA, Chorus, and PnPLoc preserve passivity~\cite{chenPnPLocUWBBased2022,corbalanChorusUWBConcurrent2019,pelkaSTDoASequentialTime2016} but bind the system to fixed infrastructure and offer no defense against an adversary that delays, replays, or overshadows beacons.
 No existing approach simultaneously provides the \textbf{\textit{scalability}}, \textbf{\textit{security}}, and \textbf{\textit{covertness}} demanded by autonomous Unmanned Aerial Vehicle (UAV) swarms, disaster-response teams, tactical deployments, and other ad-hoc networks operating in contested or remote environments~\cite{alqudsiUAVSwarmsResearch2025,liOnboardRangingBasedRelative2025,lvSurveyUnmannedAerial2023,sathayeExperimentalStudyGPS,yaoFrameworkDiscoveringGPS2023,savicConstrainedLocalizationSurvey2022}. 

\begin{figure*}[t]
  \centering
  \begin{subfigure}[b]{0.32\textwidth}
    \centering
    \includegraphics[width=\linewidth]{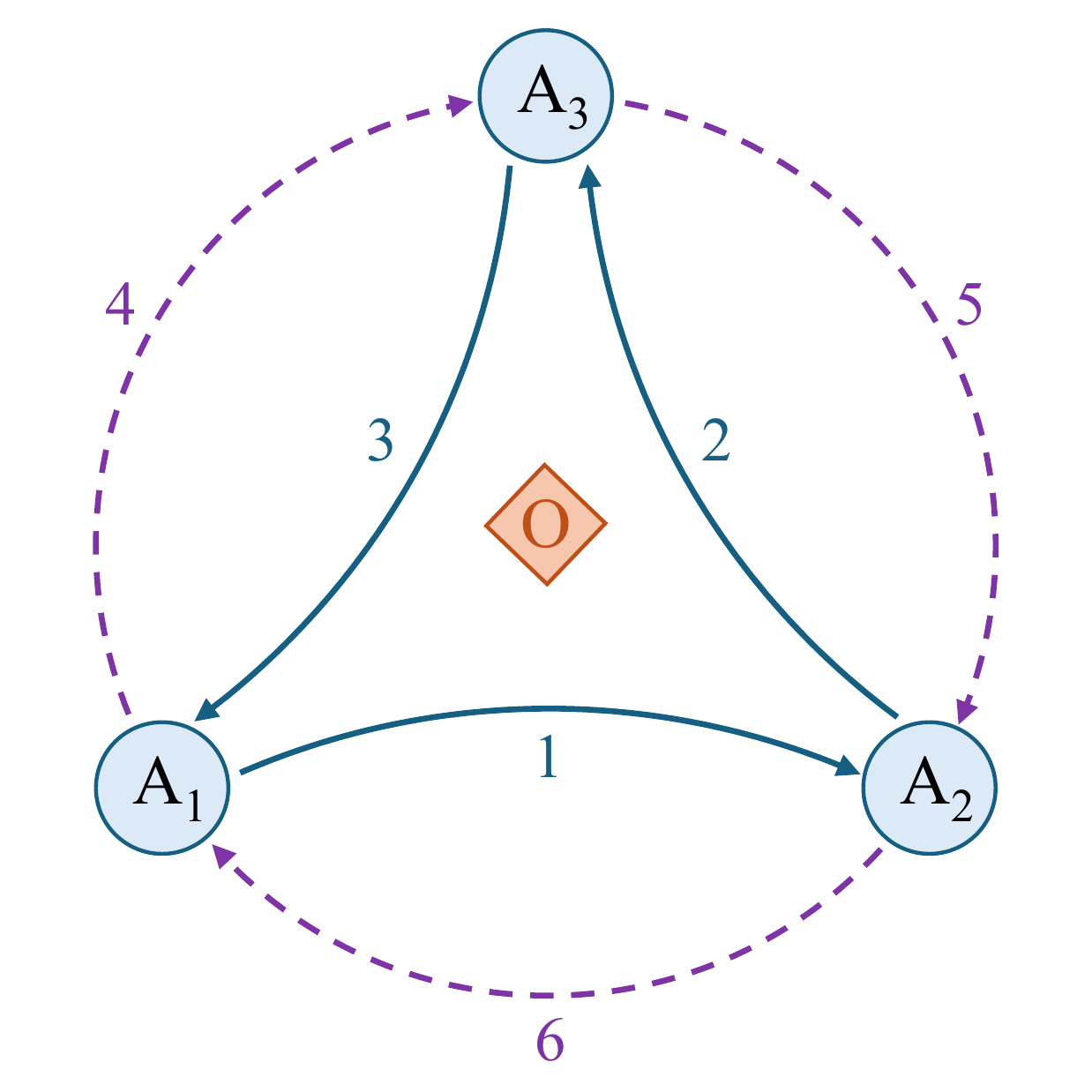}
    \caption{MMP-GDB ring}
    \label{fig:ring}
  \end{subfigure}\hfill
  \begin{subfigure}[b]{0.32\textwidth}
    \centering
    \includegraphics[width=\linewidth]{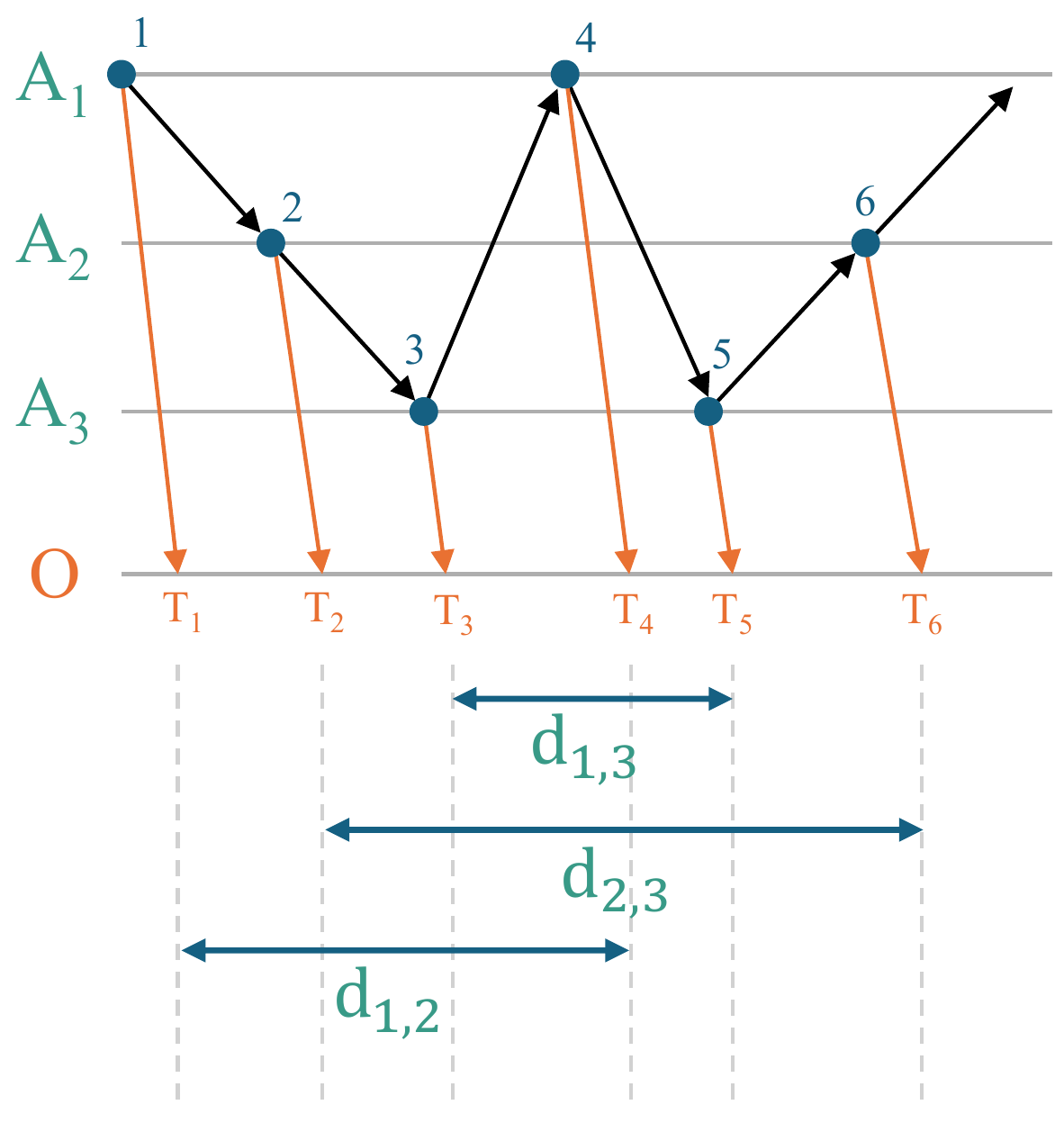}
    \caption{Observer timeline}
    \label{fig:timeline}
  \end{subfigure}\hfill
  \begin{subfigure}[b]{0.32\textwidth}
    \centering
    \includegraphics[width=\linewidth]{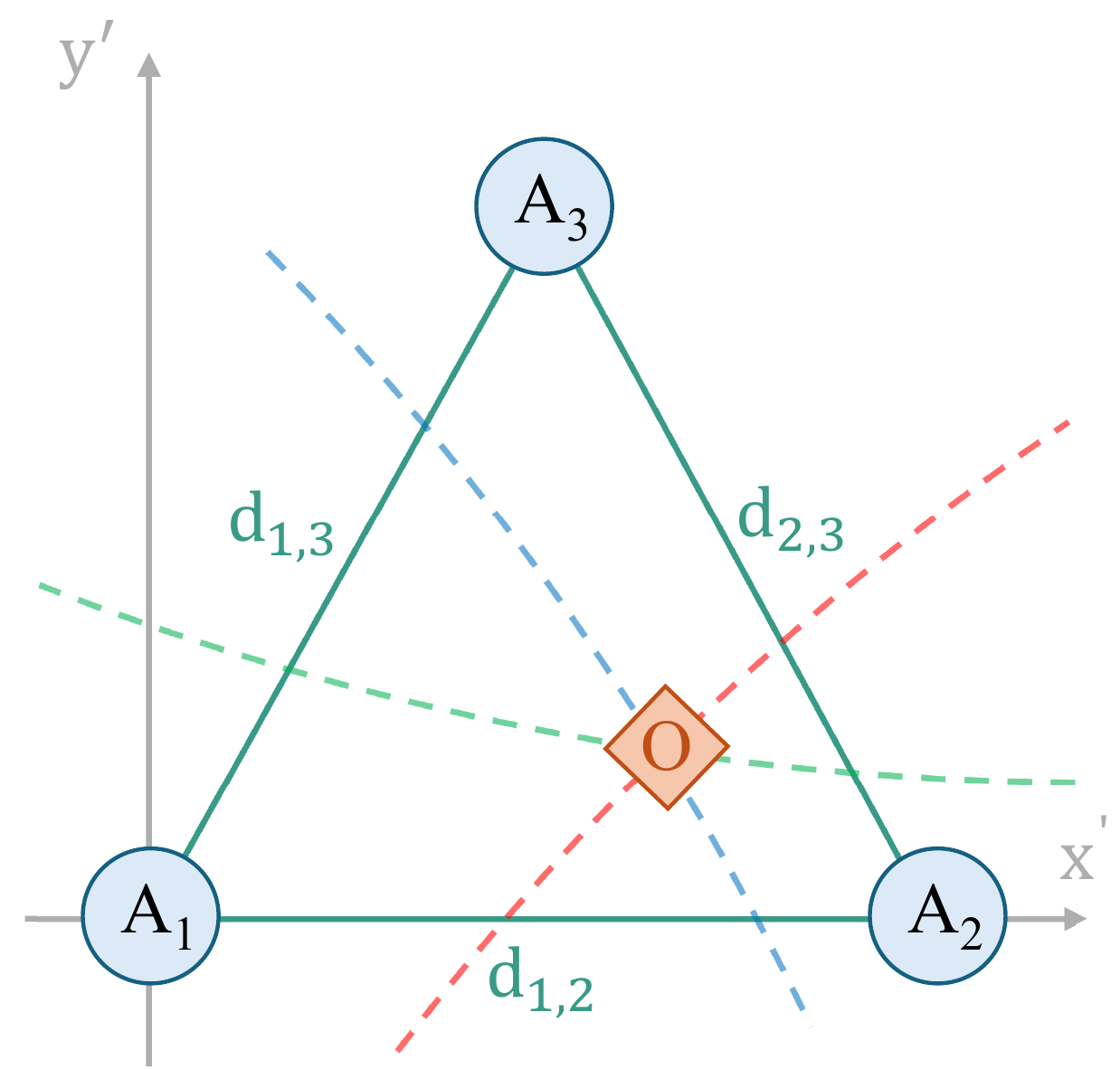}
    \caption{Relative-frame fix}
    \label{fig:frame}
  \end{subfigure}
  \caption{SPL from a single MMP-GDB round.
  \subref{fig:ring}~Three active anchors exchange six authenticated messages, forward ($1$--$3$, solid) and then reverse ($4$--$6$, dashed), while a
  passive observer $O$ overhears every message and never transmits.
  \subref{fig:timeline}~The observer timestamps the six messages, $T_1,\dots,T_6$, on its own free-running clock. Differencing the endpoints
  of each anchor-to-anchor round trip cancels the observer's propagation delay and recovers the inter-anchor distances $d_{1,3}$, $d_{2,3}$ and
  $d_{1,2}$. 
  \subref{fig:frame}~The recovered distances place the anchors in a relative frame, and the two independent pseudo-ranges intersect at the observer's position. No surveyed infrastructure or anchor--observer synchronization is required.}
  \label{fig:spl-overview}
\end{figure*}

These three properties are in tension: security requires active participation in the form of challenge/response exchanges and mutual verification of shared secrets, covertness requires radio silence, and scalability requires that adding a receiver impose no per-receiver protocol cost.
Group distance bounding (GDB) protocols partially reconcile the first two: the rapid-bit exchange produces cryptographically verifiable upper bounds on inter-node distance. 
El Defrawy et al.\ proposed the Mutual Multi-Party Group Distance Bounding (MMP-GDB) protocol, in which three or more devices arranged in a logical ring mutually verify all pairwise distances through a bidirectional sequence of authenticated challenges and responses~\cite{defrawyGDBGroupDistance2010}. 
The authors leave open \textit{``whether a passive verifier can passively establish a DB without knowing the location of (or distance to) an active one.''} 
A receive-only node cannot establish a true distance bound, since bounding requires issuing unpredictable challenges. 
We therefore ask a relaxed question: can it leverage MMP-GDB's security guarantees to compute its own position, and independently check that position against what the anchors cryptographically verified?
We answer this affirmatively, and the answer rests on three observations about MMP-GDB. 

\textbf{(i) Identifying what passive self-localization requires.} Before asking how a silent receiver can compute its position, we ask what the underlying ranging exchange must provide for self-localization to be possible at all. Without prior position information or surveyed infrastructure, the observer must recover both the anchor geometry and its own location from the timestamps it overhears, and this places concrete requirements on which messages travel between which anchors and in what order. We show that the message pattern MMP-GDB already uses (Figure~\ref{fig:ring}), with each anchor exchanging messages both forward and back across the ring so that every pair is verified in both directions, is also the minimum pattern that lets a passive observer close its own position equations from a single round. The forward half alone is not enough; the reverse half, originally added so that no single compromised anchor can shorten its claimed distance undetected, is also what lets the silent observer solve for its own location. 

\textbf{(ii) Identifying what a passive observer can still verify.} Once the observer can solve for its position, the next question is whether it has any way to tell when that position is wrong. A silent receiver cannot participate in distance bounding, so the strong guarantees that protect the anchor-to-anchor links do not directly extend to the anchor-to-observer link. We show, however, that the same set of timestamps the observer uses for its position also lets it independently recompute the inter-anchor distances, which can then be checked against the authenticated, GDB-verified distances the anchors sign and broadcast at the end of the round. We formalize this as \emph{consistency-verifiable localization}, a primitive between full distance bounding and authenticated broadcast.

\textbf{(iii) Identifying why covertness is part of the security argument.} The consistency check does not catch every attack. If the adversary delays both messages of an anchor by the same amount, the anchor geometry that the observer computes stays the same. The check passes, but the observer's position shifts. To move an observer by a chosen amount, however, the adversary must know where that observer is. The observer never transmits, so the adversary cannot learn its position over the radio channel. The adversary also cannot limit an attack to one observer. Every observer in range receives the same delayed messages, and the position error of each observer depends on its own location. One attack needs no position knowledge: an adversary that relays the entire exchange makes every observer compute the relay's location. For this attack the adversary must suppress the genuine signals at every observer, and an observer that tracks its position sees a sudden jump.

We instantiate this as \textbf{SPL} (Secure Passive Localization from Timed Ranging Exchanges), in which a small set of authenticated anchors execute the MMP-GDB protocol and an unbounded number of passive observers each, from a single round, recover all inter-anchor distances from their own reception timestamps, place the anchors into a relative coordinate frame, and resolve their own position within that frame.  Cryptographic material and hardware trust sit at the anchors; observers need no time synchronization and never transmit. 
On ultra-wideband (UWB) hardware, observers recover their position to about 10 cm at the centroid of a 5 m anchor formation.

In summary, this paper makes the following contributions:
\begin{itemize}
    \item We design SPL, a protocol that lets receive-only nodes compute their own position from a single MMP-GDB round. Observers need no surveyed anchors and no time synchronization. We show that the forward-and-reverse message order of MMP-GDB gives an observer enough timestamps to recover the three inter-anchor distances and its own position, and that a ring that only repeats its forward pass does not (Section~\ref{sec:RoleofMMPGDB}).
    \item We define \emph{consistency-verifiable localization}. The observer compares its own estimates of the inter-anchor distances with the distance bounds that the anchors sign. We derive the noise of this comparison in closed form and show that it does not depend on the positions of the anchors or of the observer. The observer can therefore fix its detection thresholds before deployment (Sections~\ref{sec:what_observers_can_verify} and~\ref{sec:delays}).
    \item We analyze SPL against an adversary that delays messages. We show that the observer detects any delay that affects the two messages of an anchor unequally, and we characterize the delays that the observer cannot detect. In simulation, the observer detects a 10\,ns delay on a single message with probability 0.99 at a false-alarm rate of 0.8\%. We also show that a compromised anchor is limited to the same undetectable delays, and that an adversary cannot use these delays to steer individual observers, because the adversary does not know where the silent observers are (Section~\ref{sec:sec_analysis}).
    \item We implement MMP-GDB and SPL on Qorvo DWM3000 UWB hardware and evaluate both in line-of-sight experiments. Observers inside the anchor formation localize with a mean error of 0.070--0.826\,m (Section~\ref{sec:eval-pos}).
\end{itemize}

\section{Background}\label{sec:background}
\paragraph{Swarm Positioning}
Cooperative robot swarms depend on position information to execute their missions. Large swarm demonstrations typically take position from an
external source like GNSS, motion capture, or other surveyed infrastructure~\cite{vasarhelyiOptimizedFlockingAutonomous2018,preissCrazyswarmLargeNanoquadcopter2017, chungLiveflyLargescaleField2016}. GNSS is unreliable indoors and trivially spoofed, and drone swarms in particular are vulnerable to spoofing~\cite{sathayeExperimentalStudyGPS,balamuruganSurveyUAVNavigation2016,ceccatoSpatialGNSSSpoofing2020,yaoFrameworkDiscoveringGPS2023}. Fixed infrastructure restricts the area where the swarm can operate. Many swarm behaviors only require knowledge of where each node is relative to its neighbors, and onboard relative localization supports them without any external infrastructure~\cite{petracekBioinspiredCompactSwarms2021,guoUltraWidebandOdometryBasedCooperative2020,nguyenPersistentlyExcitedAdaptive2020,liOnboardRangingBasedRelative2025,mcguireMinimalNavigationSolution2019,lvSurveyUnmannedAerial2023}. Most of these systems obtain inter-node range from radio frequency (RF) measurements, using UWB two-way ranging or received signal strength.

\paragraph{RF-based Ranging}
Determining the range or distance between nodes of a swarm using signal strength is perhaps the simplest method used in the relative location systems outlined above. Since radio signals lose signal strength as they propagate, the strength of the received signal can be used to estimate distance ~\cite{mcguireMinimalNavigationSolution2019, ranganathanAreWeReally2017}. However, an adversary can manipulate the estimated distance by amplifying, or relaying the signal~\cite{chenSecurityRobustnessPerformance2009}. Alternatively, time-of-flight based systems provide a more accurate approach to ranging. These systems rely on measuring how long a radio signal takes to travel from one point to another~\cite{ranganathanAreWeReally2017}. One-way ranging requires tightly synchronized clocks, since 1~ns of offset corresponds to 30~cm of error, many swarm systems instead use two-way ranging (TWR), in which a round trip cancels the clock offset between the two parties~\cite{guoUltraWidebandOdometryBasedCooperative2020, liOnboardRangingBasedRelative2025}. TWR remains sensitive to relative clock drift, which double-sided variants and clock-offset corrections compensate for~\cite{rathjePreciseRangingModeling2024, sidorenkoDecawaveUWBClock2019}, and these same corrections have been shown to be exploitable to shift measured distance~\cite{anlikerTimeChangeHow2023}. Finally, TWR is inherently one-to-one. A swarm of $N$ nodes needs on the order of $N^2$ exchanges per update, so each ranging round lengthens as the swarm grows, lowering the update rate and increasing the error from motion within a round~\cite{queraltaUWBbasedSystemUAV2020}. In both signal-strength and two-way schemes, every node must transmit to be ranged, creating an RF presence an adversary could use to enumerate the swarm. Time-difference-of-arrival (TDOA) localization can relax this requirement. TDOA has two configurations. In \emph{uplink} TDOA, a node emits a beacon whose arrival is timed at anchors in known locations~\cite{tiemannATLASOpensourceTDOAbased2016}. In \emph{downlink} TDOA, the anchors emit messages and each node measures arrival times, solving for its own position while remaining passive and placing no limit on the number of nodes the system can support~\cite{ledergerberRobotSelflocalizationSystem2015}.

\paragraph{Distance Bounding}
Brands and Chaum introduced distance bounding to counter mafia-fraud attacks~\cite{brandsDistanceBoundingProtocols1994}. A distance-bounding protocol lets a verifier establish an upper bound on its distance to a prover~\cite{brelurutSurveyDistanceBounding2016}. The verifier sends challenges to the prover during a rapid-bit exchange phase, checks each response against shared or committed information, and measures the time of flight. Later work uses distance bounding for secure localization~\cite{chiangSecurePreciseLocation2009} and adds mutual and group authentication~\cite{avoineMutualDistanceBounding2013, defrawyGDBGroupDistance2010, karlssonGroupingProofDistanceBoundingProtocolsKeep2016}. The security of these protocols has been studied extensively~\cite{avoineSecurityDistanceBoundingSurvey2019,brelurutSurveyDistanceBounding2016,rasmussenLocationPrivacyDistance2008,singeleeDistanceBoundingNoisy2007}.

\paragraph{Group Distance Bounding}
Certain scenarios involve multiple provers and multiple verifiers. GDB protocols address these with one-to-many, many-to-one, or many-to-many distance bounds. A naive approach would be to simply execute pairwise mutual distance bounding between every party in the group; El Defrawy et al. instead proposed several GDB variants~\cite{defrawyGDBGroupDistance2010}. Our work builds on MMP-GDB, in which every party wishes to establish a distance bound with every other party in the group. The protocol proceeds in three phases. In the commitment phase, each party broadcasts a signed commitment (a cryptographic hash) to a freshly generated random bit string. The bit strings themselves remain secret until they are used. In the rapid-bit exchange, the parties order themselves in a logical ring and send messages in the bidirectional ring: a forward pass followed by a reverse pass, so that every pair exchanges messages in both directions. Each party transmits when it receives the preceding message. Figure~\ref{fig:ring} depicts the message pattern for three parties. The figure labels the parties as anchors and also shows an observer $O$, which we introduce in Section~\ref{sec:sys_model}. Each response is the XOR of the incoming challenge and the responder’s committed bits. In the verification phase, because every message is broadcast, any party can recover each responder’s bit string from the observed challenges and responses and check it against the prior commitment. A forged or replayed message fails this check, because the adversary cannot produce a response consistent with a commitment fixed before the exchange began. Each party then computes the pairwise distances from its own observed times of flight, and the parties broadcast their computed distances in signed messages. Because all parties participate in the same broadcast exchange, a node cannot delay its messages to some participants and not others; it must delay them to all or none ~\cite{defrawyGDBGroupDistance2010}. MMP-GDB is secure against distance fraud as long as the group contains at least two honest neighboring nodes in the ring, since the active distance bound between those honest neighbors cannot be influenced by any other node ~\cite{defrawyGDBGroupDistance2010}. While the original protocol scales to three or more parties, we base our system on the three-party variant.



\section{Threat Model}\label{sec:attacks}
We consider an adversary whose primary goal is \emph{location spoofing}: causing one or more nodes of a swarm to compute an incorrect position, whether absolute or relative to their neighbors, so that they deviate from their intended trajectories, collide with one another or with obstacles, or otherwise fail their mission. A secondary goal is \emph{node discovery}: determining the existence, number, or positions of the swarm's nodes, particularly those that intend to remain silent, which would break their covertness and enable targeted attacks.

The adversary controls the wireless channel. We model it as a Dolev--Yao adversary~\cite{dolevSecurityPublicKey1983} that can eavesdrop on, inject, replay, and relay any transmission within radio range, extended with the physical-layer capabilities that a message-level model omits~\cite{popperInvestigationSignalMessage2011}. In particular, it can
\begin{itemize}
    \item \emph{delay} a transmission by an arbitrary amount, or attempt to \emph{advance} its apparent arrival by anticipating or predicting its content;
    \item \emph{manipulate signal strength} by attenuating, amplifying, or overshadowing a transmission;
    \item \emph{relay} the transmissions of an entire positioning system, recording them at one location and rebroadcasting them in real-time (meaconing);
    \item \emph{compromise} a subset of nodes, including any that provide positioning references such as anchors or beacons, gaining full control of their transmissions and key material; and
    \item \emph{jam} the channel within radio range.
\end{itemize}
A manipulation the adversary injects over the air reaches every receiver in range of it. Targeting a single node requires directional transmission or physical proximity to that node. The adversary knows the positioning protocol in use and can observe any node that transmits, but has no a priori knowledge of the positions of nodes that do not.

The adversary is computationally bounded. It cannot forge signatures, invert commitments, or recover honest nodes' key material. In other words, it cannot produce a message that would be attributed to an honest node. It is bound by physics, so it cannot make a signal propagate faster than light, though it may exploit the receiver to make a signal \emph{appear} to arrive early. Side channels such as visual or radar detection of nodes, and unintended emissions from receivers, are outside our model. Jamming used purely to deny service is likewise out of scope, but jamming used as part of a spoofing attack, for example to suppress a legitimate signal so that a delayed copy is accepted, is not.

\subsection{Attacks on Ranging}\label{sec:distmanip}
An adversary may choose to attack the distance sensing process between one or more nodes of the swarm in order to achieve its goal. In general, it may systematically attempt to enlarge or reduce the measured distance. Systems that implement time-of-flight ranging are more accurate than signal-strength systems (Section~\ref{sec:background}) but are no more robust to attack. The adversary need not change the content of the message. Instead, it can rely on several techniques to either increase the time of flight (enlarging the distance) or decrease the time of flight (reducing the distance). If the content of the ranging message is known or otherwise predictable, the attacker can transmit an advanced copy that arrives before the legitimate signal, or detect the first symbols of a message and commit to its remainder early~\cite{clulowFarDistanceBoundingAttacks2006}. Cryptographic protections narrow this attack but do not eliminate it. Distance reduction has been demonstrated against IEEE~802.15.4z ranging with its scrambled timestamp sequence enabled~\cite{leuGhostPeakPractical}. Enlargement demands even less of the adversary, since it requires no prediction at all. The attacker jams or annihilates the receipt of the legitimate copy and transmits a delayed version~\cite{popperInvestigationSignalMessage2011, singhUWBEDDistanceEnlargement}. 

\subsection{Attacks on TDOA Localization}
Under our threat model, an adversary can attack uplink and downlink TDOA (Section~\ref{sec:background}) in three ways. The first is \emph{message forgery}. Without authentication, nothing ties a message to its sender. The adversary can impersonate a drone in uplink, injecting beacons that place phantom drones in the swarm, or impersonate an anchor in downlink, broadcasting messages or anchor positions of its choosing. Falsified anchor positions alone have been shown to hijack a UWB-localized drone swarm~\cite{shariatUWBBasedPositioningNot2025}. Cryptographic authentication defeats forgery, but it establishes only who sent a message and what it says, not when the message arrived. The second is \emph{time-of-flight manipulation}, which exploits exactly this gap. The techniques of Section~\ref{sec:distmanip} apply directly since the adversary need not alter an authenticated message to delay or advance it. However, rather than enlarging or reducing a single range, a timing perturbation on one message shifts every pseudo-range computed from it.  Because pseudo-ranges are constructed upon \emph{differences} of arrival times, even a non-negative delay lengthens some intervals and shortens others, pushing a pseudo-range in either direction. The third is \emph{time synchronization manipulation}. Both configurations require the anchors to share a time base, maintained either by a wired backhaul, which binds the system to fixed infrastructure, or by over-the-air synchronization messages, which the adversary can delay~\cite{stockerSecureScalableUWBbased2020}. A desynchronized anchor offsets every arrival time it reports or every transmission it makes, impacting the performance of the localization system.

\section{Secure Passive Localization}
SPL addresses these attacks by letting an unbounded number of silent nodes localize themselves from the timing of a secure ranging exchange that a few other nodes already perform, combining the integrity of distance bounding with the passivity and scale of downlink TDOA.

\subsection{System Model} \label{sec:sys_model}
In SPL, a small subset of the swarm's nodes (e.g., UAVs) serves as \emph{active anchors} $\mathcal{A} = \{A_1, A_2, A_3\}$. Active anchors exchange challenges and responses to mutually verify their distance bounds according to the MMP-GDB protocol. The remaining nodes, $\mathcal{O} = \{O_1, \dots, O_n\}$, act as \emph{passive observers}: they listen to these exchanges and never transmit. Because passive observers impose no cost on the protocol, $n$ is unbounded. Adding or removing an observer changes nothing for the anchors or for other observers. All nodes are within mutual radio range, and observers have no prior knowledge of anchor positions. Table~\ref{tab:notation} summarizes our notation.



\begin{table}[t]
  \caption{Notation and Symbols}
  \label{tab:notation}
  \small
  \begin{tabular}{@{}ll@{}}
    \toprule
    Symbol & Definition \\
    \midrule
    $A_i$, $O$ & Active anchor $i$; passive observer \\
    $\mathbf{p}_O$ & Position of $O$ in the anchors' relative frame \\
    $d_{i,j}$, $d_{i,O}$ & Distance $A_i$--$A_j$; distance $A_i$--$O$ \\
    $t_{i,j}$, $t_{i,O}$ & Corresponding propagation times ($d/c$) \\
    $\delta_i$ & Known processing delay at $A_i$ \\
    $T_m$ & Observer's timestamp of the $m$-th message \\
    $\Delta_{m,n}$ & Interval $T_m - T_n$ \\
    $\rho_{i,j}$ & Pseudo-range $d_{i,O} - d_{j,O}$ \\
    $\hat{d}^{\,\mathrm{obs}}_{i,j}$, $d^{\mathrm{auth}}_{i,j}$ & Observer's estimate; anchor-signed distance bound \\
    $\epsilon_{i,j}$ & Consistency residual $\bigl|\hat{d}^{\,\mathrm{obs}}_{i,j} - d^{\mathrm{auth}}_{i,j}\bigr|$ \\
    $\eta_m$; $\mu_i$, $\nu_i$ & Delay on message $m$; common and differential delay of $A_i$ \\
    $\sigma_t$, $\sigma_{i,j}$ & Timestamp noise; residual standard deviation \\
    $\tau_{i,j} = \kappa\sigma_{i,j}$ & Per-pair detection threshold \\
    $c$ & Speed of light \\
    \bottomrule
  \end{tabular}
\end{table}

Each anchor's processing delay $\delta_i$ is a fixed hardware constant, known to every node before deployment. Observers keep a free-running local clock and are not synchronized with the anchors or with each other. Each observer is provisioned with the anchors' public keys, so it can attribute every message to a legitimate anchor, identify each message's originator and position in the round, and verify each recovered bit string against the sender's commitment before accepting any position derived from it. A passive observer therefore trusts the content of the active anchors' messages, but not their timing: a message's signature establishes who sent it and what it says, not when or along what path it arrived.

\subsection{Overview}
An observer turns one round of MMP-GDB into a position and a consistency check. This process is illustrated in Figure~\ref{fig:spl-overview}. First, the active anchors run one round of MMP-GDB as described in Section~\ref{sec:background} (Figure~\ref{fig:ring}). In parallel, the passive observer overhears every challenge and response, verifies each against the sender's commitment, and records arrival times of all messages on its own clock (Figure~\ref{fig:timeline}). From these six timestamps alone, the observer computes its own estimates of the distances between the anchors. Next, the anchor distances let the observer build its own coordinate frame, where pseudo-range measurements locate the observer within that frame (Figure~\ref{fig:frame}). Lastly, the observer compares its distance estimates against the distance bounds the anchors signed, which lets it detect message delay attacks.

SPL's output is each observer's position relative to the active anchors. Because every observer hears the same MMP-GDB round and constructs its coordinate frame by the same convention, all observers localize within a single shared frame defined by the anchors' geometry. Many swarm coordination tasks, such as formation keeping and collision avoidance, depend primarily on where nodes are relative to one another~\cite{chenSurveyRobotSwarms2022,liOnboardRangingBasedRelative2025}, and SPL provides this relative picture without any fixed infrastructure. Absolute location can follow directly if the anchors have a trusted location source and broadcast their signed positions. In a swarm, the active anchor role falls to nodes that can afford to transmit, while the rest localize silently. Anchor roles need not be permanent; rotating them among nodes would spread the cost of transmitting. We evaluate fixed roles in this work and leave dynamic assignment and anchor rotation to future work.

\subsection{Extracting Geometry and Pseudo-Ranges}\label{sec:extract}
The observer recovers everything it needs from message sequences within the MMP-GDB protocol that originate at and return to the same anchor. Consider messages 3, 4, and 5 in Figure~\ref{fig:timeline}. This sequence comprises the interval from $T_3$ to $T_4$ and $T_4$ to $T_5$.

The interval from $T_3$ to $T_4$ compares two paths that begin with $A_3$'s challenge to $A_1$. The first is the challenge's direct time of flight to the observer. The second is the time of flight to $A_1$, $A_1$'s processing delay, and the reply's time of flight to the observer. The interval is the difference between the two:
\begin{equation}
\Delta_{4,3} \triangleq T_4 - T_3 = \bigl(t_{1,3} + \delta_1 + t_{1,O}\bigr) - t_{3,O}. \label{eq:delta_43}
\end{equation}

The interval from $T_4$ to $T_5$ compares the same two paths, now beginning with $A_1$'s reply to $A_3$. Again, the interval is the difference between the two:
\begin{equation}
\Delta_{5,4} \triangleq T_5 - T_4 = \bigl(t_{1,3} + \delta_3 + t_{3,O}\bigr) - t_{1,O}. \label{eq:delta_54}
\end{equation}

Adding $\Delta_{4,3}$ and $\Delta_{5,4}$ removes terms dependent on time of flight to the observer. With known processing delays, this yields the distance between $A_1$ and $A_3$:
\begin{equation}
d_{1,3} = \frac{c\,(\Delta_{4,3} + \Delta_{5,4} - \delta_1 - \delta_3)}{2}. \label{eq:d_13}
\end{equation}
Subtracting $\Delta_{5,4}$ from $\Delta_{4,3}$ instead removes terms that depend on the times of flight between anchors. This is the observer's \emph{pseudo-range}, the range difference used in TDOA localization:
\begin{equation}
\rho_{1,3} \triangleq d_{1,O} - d_{3,O} = \frac{c\,(\Delta_{4,3} - \Delta_{5,4} - \delta_1 + \delta_3)}{2}. \label{eq:rho_13}
\end{equation}

The same holds for $A_2$ and $A_3$, using the intervals $\Delta_{3,2}$ and $\Delta_{6,5}$ on either side of the ring's reversal:
\begin{equation}
d_{2,3} = \frac{c\,(\Delta_{3,2} + \Delta_{6,5} - \delta_2 - \delta_3)}{2}, \label{eq:d_23}
\end{equation}
\begin{equation}
\rho_{2,3} \triangleq d_{2,O} - d_{3,O} = \frac{c\,(\Delta_{6,5} - \Delta_{3,2} - \delta_2 + \delta_3)}{2}. \label{eq:rho_23}
\end{equation}

Linear combinations of the same timestamps recover the remaining pair. 
\begin{equation}
d_{1,2} = c\,(T_4 - T_1 - \delta_1 - \delta_2 - \delta_3) - d_{1,3} - d_{2,3}, \label{eq:d_12}
\end{equation}
\begin{equation}
\rho_{1,2} \triangleq d_{1,O} - d_{2,O} = \rho_{1,3} - \rho_{2,3}. \label{eq:rho_12}
\end{equation}


Every quantity the observer extracts is a difference of its own timestamps. Its unknown clock offset therefore cancels throughout, and the anchors' known processing delays take the place of a shared time base. The observer needs no synchronization with the anchors or with any other observer.

\subsection{The Role of MMP-GDB}\label{sec:RoleofMMPGDB}
SPL builds on MMP-GDB for two reasons: its security properties limit how an adversary can manipulate the messages the observer relies on, and its message structure provides the information necessary for passive localization. MMP-GDB sends its messages forward around the ring and then reverses, $A_1 \to A_2 \to A_3 \to A_1$ followed by $A_1 \to A_3 \to A_2 \to A_1$, a structure its designers introduced so that every pair of anchors verifies its distance in both directions~\cite{defrawyGDBGroupDistance2010}. Recognizing that this structure also provides the information for passive localization is a contribution of this work.

The observer's six timestamps form a linear system in seven unknowns: the start time of the round, the three times of flight between anchors, and the three times of flight from the anchors to the observer. The rank of this system determines how many independent quantities the observer can recover. For MMP-GDB's bidirectional ring, the rank is 6, one short of the number of unknowns. The one combination the observer cannot resolve is a common shift of the start time $t_0$ against all three of its flight times. This shift leaves the three anchor distances and the pseudo-ranges unchanged, so a rank of 6 determines everything SPL needs for localization. A ring that repeats its forward pass, for example $A_1 \to A_2 \to A_3 \to A_1 \to A_2 \to A_3$ has rank 4. Every interval between messages from the same sender spans the same full loop, so the observer recovers only the loop's total length, never an individual distance or a pseudo-range.

SPL uses three anchors because three is the minimum for two-dimensional localization: three distances fix the anchor triangle, and two independent pseudo-ranges fix the observer within it. Three anchors also mean that, with at most one compromised, every anchor pair has an honest endpoint whose measurement the observer can check against.

\subsection{From Timestamps to Localization}
Once the observer holds the anchor geometry and two pseudo-ranges, localizing itself is a standard TDOA problem~\cite{fangSimpleSolutionsHyperbolic1990,chanSimpleEfficientEstimator1994}. The only departure from conventional TDOA is that the observer constructs the anchor positions itself rather than receiving them from a survey.

The three anchor distances fix the anchor triangle up to translation, rotation, and reflection. The observer removes these freedoms by convention, placing $A_1$ at the origin, $A_2$ on the positive $x$-axis, and $A_3$ in the upper half-plane (Figure~\ref{fig:frame}). Because every observer applies the same convention to the same round, all observers share this frame.

Each pseudo-range then defines a hyperbola with foci at two of the anchors, and the observer lies where the two hyperbolas intersect. We compute this intersection with a standard closed-form solution, optionally refined iteratively. 

The closed form can return up to two candidates. Squaring the pseudo-range equations admits extraneous roots, so the observer discards any candidate that does not satisfy the original equations. If both candidates remain, the hyperbolas genuinely intersect twice. This two-fold ambiguity is inherent to three-anchor TDOA~\cite{fangSimpleSolutionsHyperbolic1990}, arises mainly outside the anchor triangle, and cannot be resolved from a single round. In deployment, the observer rarely relies on a single round. An observer that tracks its position across rounds can select the candidate consistent with its previous estimate. Fusing successive fixes with inertial measurements in a Kalman filter, a common approach for UWB localization on UAVs~\cite{kramaricComprehensiveSurveyShortDistance2025}, resolves the ambiguity as the observer moves while also smoothing noise. Alternatively, positioning anchors so that observers remain within the anchor triangle avoids the ambiguous region altogether.

\subsection{Consistency-Verifiable Localization}
\label{sec:what_observers_can_verify}
The localization described so far occurs during a single round, the six messages of one forward-and-reverse pass around the ring (Figure~\ref{fig:ring}). MMP-GDB, however, runs many rounds of rapid-bit exchange before distance bounds are completed. Once all rounds are complete, the anchors reveal their committed bit strings, verify one another's responses, and broadcast the distance bounds they measured on their own clocks, $d^{\text{auth}}_{i,j}$, in signed messages. The observer follows the same sequence passively, and its positions are provisional until anchor commitments are revealed. During the exchange, it computes its distance estimates $\hat{d}^{\text{obs}}_{i,j}$ and position from each round's timestamps, but it cannot yet confirm that the messages it timestamped were genuine. When the anchors reveal their bit strings, it verifies every response against the committed values, confirming that each message came from a legitimate anchor. When the signed bounds arrive, it can finally check whether the messages' timing was manipulated, by comparing two independent views of the anchor geometry: its own, derived from when messages reached it, and the anchors', derived from their mutual distance bounding. For each anchor pair, it compares the two through the consistency residual:
\begin{equation}
\epsilon_{i,j} \triangleq \left|\hat{d}^{\text{obs}}_{i,j} - d^{\text{auth}}_{i,j}\right|.
\label{eq:consistency_residual}
\end{equation}
If no one has manipulated the signals the observer timestamped, the two agree to within measurement noise. A significant discrepancy indicates that one or more of its timestamps has been corrupted.  Because the anchors' measurements are independent of the observer's, this comparison is where SPL's redundancy comes from. We call a position estimate that passes this check \emph{consistency-verifiable}. Section~\ref{sec:sec_analysis} defines how large a discrepancy is considered significant and identifies attack scenarios that circumvent this check. As a secondary check, the observer also verifies that its three distance estimates satisfy the triangle inequality, which no physical arrangement of anchors can violate. If either check fails, the observer discards the exchange's provisional positions.

\section{Security Analysis}\label{sec:sec_analysis}
SPL's security rests on three assumptions beyond the general threat model of Section~\ref{sec:attacks}. First, the adversary can enlarge a distance but not reduce it. Every message in the rapid-bit exchange carries fresh, unpredictable challenge or response bits, so the adversary cannot transmit an advanced copy. Furthermore we assume a physical layer that resists early detection attacks~\cite{jooProtectingHRPUWB2023}. An adversary can delay messages, in particular on the path to the observer, which distance bounding does not protect. Therefore, every timing perturbation $\eta_m$ an attacker applies to message $m$ satisfies $\eta_m \geq 0$. Second, at most one anchor may be compromised. With three anchors any two honest anchors are ring neighbors and MMP-GDB's resistance to distance fraud holds~\cite{defrawyGDBGroupDistance2010}. Third, each anchor's processing delay $\delta_i$ is known to every node, constant, and as short as its hardware allows. No anchor, honest or compromised, can compute a response faster than assumed. Dedicated distance-bounding hardware achieves delays below 100~ns for a full UWB rapid-bit exchange~\cite{tippenhauerUWBRapidbitexchangeSystem2015}. In this section we therefore analyze what an adversary can achieve through time-of-flight delays, what manipulations SPL detects, and what threats remain.

\subsection{Common and Differential Delays}\label{sec:delays}
Substituting delayed timestamps $\tilde{T}_m = T_m + \eta_m$ into Equations~\eqref{eq:d_13}--\eqref{eq:rho_12} shows how each delay on the anchor-to-observer path propagates. Each anchor transmits exactly two messages per round ($A_1$ sends messages 1 and 4, $A_2$ sends 2 and 6, and $A_3$ sends 3 and 5), so any delay vector decomposes per anchor into a \emph{common} component $\mu_i$, the mean delay applied to the anchor's two messages, and a \emph{differential} component $\nu_i$, half their difference. For $A_3$, for example, $\eta_3 = \mu_3 - \nu_3$ and $\eta_5 = \mu_3 + \nu_3$. In this decomposition the consistency residuals become
\begin{equation}
\epsilon_{1,3} = c|\nu_3|, \quad \epsilon_{2,3} = c|\nu_2 - \nu_3|, \quad \epsilon_{1,2} = c|2\nu_1 - \nu_2|,
\label{eq:residuals}
\end{equation}
while the pseudo-ranges shift by
\begin{equation}
\tilde\rho_{1,3} - \rho_{1,3} = c(\mu_1 - \mu_3) + c\nu_1, \quad \tilde\rho_{2,3} - \rho_{2,3} = c(\mu_2 - \mu_3).
\label{eq:pr_shift}
\end{equation}
The residuals depend only on the differential components, and the pseudo-ranges on both. Any delay that treats an anchor's two messages unequally therefore distorts the observer's view of the anchor geometry and is caught by the consistency check once it exceeds the detection threshold, whereas a delay common to both of an anchor's messages shifts the pseudo-ranges while leaving every residual at zero. To corrupt an observer's position without detection, an adversary must therefore delay each anchor's two messages by the same amount, to within the noise floor, while delaying different anchors by different amounts.

\begin{figure}
    \centering
    \includegraphics[width=1\linewidth]{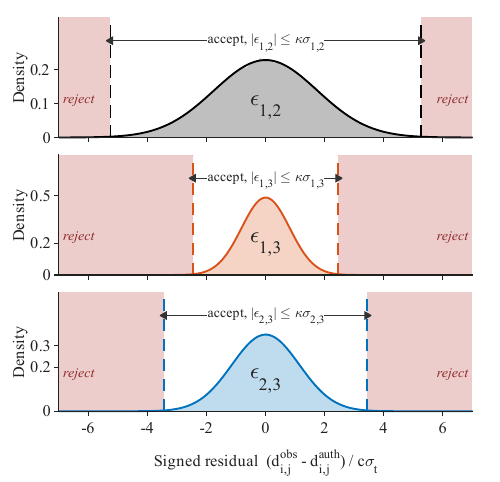}
    \caption{Consistency residuals for each anchor pair without attack, normalized by $c\sigma_t$. Note the differing widths: each residual carries different noise, so each pair receives its own threshold $\tau_{i,j} = \kappa\sigma_{i,j}$ (dashed). Positions with any residual in a shaded region are rejected.}
    \label{fig:threshold}
\end{figure}

Absent an attack, timing noise will cause $\hat{d}^{\text{obs}}_{i,j}$ and $d^{\text{auth}}_{i,j}$ to disagree slightly. As a result, each residual has a noise floor, and the observer flags an attack only when a residual exceeds a set threshold. The noise floor follows directly from the distance formulas of Section~\ref{sec:extract}. Each observer-derived distance is a weighted sum of timestamps, and because timestamp errors are independent, their variances add, each scaled by the square of its weight. For example, $d_{1,3}$ in Equation~\eqref{eq:d_13} combines two timestamps with weights $\pm 1/2$, giving a standard deviation of $c\sigma_t/\sqrt{2}$; the same reasoning gives $c\sigma_t$ for $d_{2,3}$ and $\sqrt{5/2}\,c\sigma_t$ for $d_{1,2}$. Adding the anchors' own ranging noise gives each residual's total standard deviation $\sigma_{i,j}$, and the observer sets its threshold to $\tau_{i,j} = \kappa\sigma_{i,j}$, choosing $\kappa$ for a target false-alarm rate. Figure~\ref{fig:threshold} visualizes the selection of attack thresholds. Crucially, these weights are fixed by the protocol's message structure and do not involve any distances or positions. An observer can therefore set its thresholds before it knows where it is or how the anchors are arranged.

\subsection{Security Evaluation}\label{sec:detection}
\begin{figure}[!t]
    \centering
    \includegraphics[width=1\linewidth]{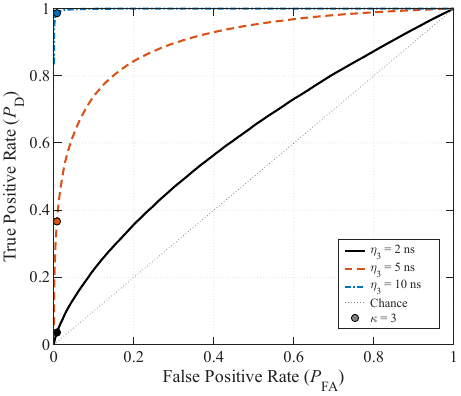}
    \caption{Detection of a single delayed message. ROC curves for the per-pair consistency test when the adversary delays message 3 by $\eta_3 = 2$, 5, or 10\,ns, over $10^5$ Monte Carlo trials per hypothesis with $\sigma_t = 1.2$\,ns noise on every observer and anchor timestamp. Markers show the operating point at $\kappa = 3$.}
    \label{fig:roc}
\end{figure}

We evaluate detection by Monte Carlo simulation. Three anchors form a 10\,m equilateral triangle with the observer at its centroid, and Gaussian noise with $\sigma_t = 1.2$\,ns is added to every observer and anchor timestamp. Each authenticated distance $d^{\text{auth}}_{i,j}$ is the mean of the three anchors' estimates for that pair. We first run $10^5$ trials without attack to estimate each residual's standard deviation $\sigma_{i,j}$, then apply the per-pair test of Section~\ref{sec:delays}: the observer flags an attack when $\max_{i,j} |\hat{d}^{\text{obs}}_{i,j} - d^{\text{auth}}_{i,j}| / \sigma_{i,j} > \kappa$. The adversary delays the observer's reception of message 3 by $\eta_3$, the simplest differential delay, which by Equation~\eqref{eq:residuals} raises $\epsilon_{1,3}$ and $\epsilon_{2,3}$ by $c\eta_3/2$ each. Figure~\ref{fig:roc} shows receiver operating characteristic (ROC) curves over $10^5$ attack trials for $\eta_3 = 2$, 5, and 10\,ns. At $\kappa = 3$, the false-alarm rate is 0.8\%, and the observer detects a 10\,ns delay with probability 0.99 and a 5\,ns delay with probability 0.36. A 2\,ns delay, comparable to the timing noise, remains close to undetectable.

\subsection{Limits of the Consistency Check}\label{sec:remaining}
\emph{Meaconing.} A relay that records the entire exchange at a point $R$ and rebroadcasts it delays each anchor's two messages equally by construction, displacing every observer that accepts the relayed messages to $R$. This is the one common-delay attack that needs no knowledge of observer positions, which makes it the strongest external attack in our model, though it still requires suppressing the genuine signal at each observer. An observer that tracks its position across rounds also sees its solution jump by $\|R - \mathbf{p}_O\|$ when the relay takes over; avoiding the jump, as in a seamless GNSS takeover, again requires the observer's true position.

\emph{Compromised anchor.} A compromised anchor cannot reply early, since each response depends on a challenge it has not yet received. If it replies late on only some of its messages, the honest anchors' measurements of its distances disagree and the round is rejected. If it replies late by the same amount $D$ on every message, every participant consistently observes it $cD/2$ farther away: the honest anchors sign the enlarged distances, the observer computes the same values, and the check passes. The resulting displacement is untargeted, since the anchor knows no more about observer positions than an external adversary does. A false distance announcement disagrees with the honest anchor that announces the same pair and is rejected. 

\section{Implementation and Performance Evaluation}

\subsection{Methodology}\label{sec:eval-method}


\label{sec:hardware_testbed}
\begin{figure}[!t]
    \centering
    \includegraphics[width=1\linewidth]{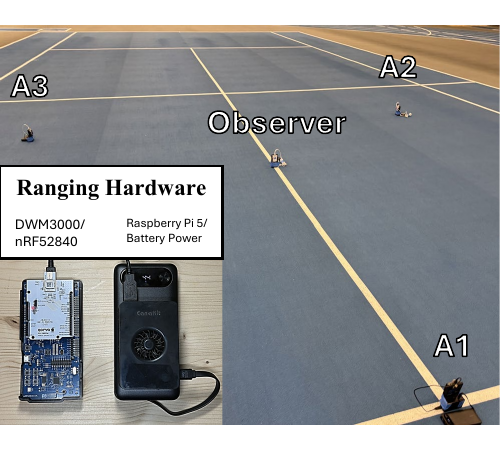}
    \caption{The anchors and observer use Qorvo DWM3000 UWB module with an nRF52840 micro controller and Raspberry Pi 5 for remote control of the UWB module.}
    \label{fig:placeholder}
\end{figure}

We implemented both the MMP-GDB and SPL protocols using the Qorvo DWM3000 UWB ~\cite{DWM3000Qorvo} module paired with a Nordic Semiconductor nRF52840-DK microcontroller ~\cite{NRF52840DK}. The microcontroller and UWB transceiver were paired with a Raspberry Pi 5 and battery power supply to enable remote control and data collection (Figure~\ref{fig:placeholder}).
The nRF52840 utilizes the Zephyr real-time operating system (RTOS) to drive the DWM3000 over the serial peripheral interface (SPI) using the existing Decawave application programming interface (API). The DWM3000 provides TX/RX scheduling and message time stamping. Above this radio layer, the protocol layer implements the MMP-GDB state machine and SPL localization. The observer consumes the same message frames as the active participants but never transmits.

All radios operate on UWB channel 9 with a 64\,MHz pulse repetition frequency, a 128-symbol preamble, and a 6.8\,Mbps data rate, without the IEEE 802.15.4z scrambled timestamp sequence. For our experimental evaluation, each anchor's processing delay is a fixed constant. Every anchor schedules its response 8\,ms after the reception that triggers it, using the DW3000's delayed-transmit function. This pre-configured processing time allows for logging of data to facilitate experimentation, but makes the interval orders of magnitude longer than the delays achieved by dedicated distance-bounding hardware~\cite{tippenhauerUWBRapidbitexchangeSystem2015}. We recognize that future work should minimize the processing delay in order to meet the hardware assumptions of Section~\ref{sec:sec_analysis}. The DW3000 schedules delayed transmissions on a 512-tick grid of about 8\,ns, so each response leaves up to 8\,ns before its requested time, depending on where the triggering reception falls on that grid~\cite{decawaveDW3000UserManual2019}. A processing delay on this hardware is therefore constant only to within 8\,ns. Our prototype uses this requested delay as a fixed constant in all ranging computations. Comparing it with each anchor’s transmit timestamps shows that, across all 45{,}298 responses in our testing, the \textit{actual} delay is shorter by 3.9\,ns on average (standard deviation 2.3\,ns, range 0--8\,ns). Because the interval is long, a relative clock offset of 1\,ppm between anchors also introduces about 8\,ns of error, which we correct using the DW3000's clock-offset estimate~\cite{sidorenkoDecawaveUWBClock2019}. Such corrections can be exploited by replay attacks~\cite{anlikerTimeChangeHow2023}, a trade-off we accept to better assess SPL.

\subsubsection{Test Procedure}
Three anchors were placed at the vertices of an equilateral triangle, repeated at 5\,m and 10\,m sides. The passive observer occupied three varying positions: the centroid, the midpoint of edge $A_1A_2$, and a point outside the convex hull. Positions were surveyed by a calibrated laser distance measurement device. All links were line-of-sight and all tests were conducted in an indoor track and field facility. Each configuration comprises 10 runs, where every message of the rapid-bit exchange was validated against the hashed broadcast commitment. Four quantities are recorded: active and passive inter-anchor distance error against the same physical baseline, SPL position error, and the largest pairwise  residual $\max\epsilon_{i,j}$ used by the security check. Results are summarized in Table \ref{tab:ranging-results}.
Anchor roles were fixed rather than dynamically elected as MMP-GDB specifies, meaning every trial exercises the same links in the same order, making per-link behavior observable.

\begin{table*}[t]
\centering
\small
\setlength{\tabcolsep}{4pt}
\caption{Measured inter-anchor distance error, SPL position error, and maximum consistency residual $\max\epsilon_{i,j}$ for two anchor geometries and three observer placements. Mean, standard deviation, and maximum are over 10 runs per configuration.}
\label{tab:ranging-results}
\begin{tabular}{
    l
    *{6}{S[table-format=1.3]}
    *{3}{S[table-format=2.3]}
    *{3}{S[table-format=1.3]}
}
\toprule
& \multicolumn{3}{c}{\textsc{Active MMP-GDB}}
& \multicolumn{3}{c}{\textsc{Passive MMP-GDB}}
& \multicolumn{3}{c}{\textsc{Passive Localization}}
& \multicolumn{3}{c}{\textsc{Security Check}} \\
\cmidrule(lr){2-4}\cmidrule(lr){5-7}\cmidrule(lr){8-10}\cmidrule(lr){11-13}
& \multicolumn{3}{c}{\footnotesize\emph{Inter-Anchor distance error (m)}}
& \multicolumn{3}{c}{\footnotesize\emph{Inter-Anchor distance error (m)}}
& \multicolumn{3}{c}{\footnotesize\emph{SPL position error (m)}}
& \multicolumn{3}{c}{\footnotesize\emph{$\max{\epsilon_{i,j}}$}} \\
Observer placement
& \multicolumn{1}{c}{Mean} & \multicolumn{1}{c}{$\sigma$} & \multicolumn{1}{c}{Max}
& \multicolumn{1}{c}{Mean} & \multicolumn{1}{c}{$\sigma$} & \multicolumn{1}{c}{Max}
& \multicolumn{1}{c}{Mean} & \multicolumn{1}{c}{$\sigma$} & \multicolumn{1}{c}{Max}
& \multicolumn{1}{c}{Mean} & \multicolumn{1}{c}{$\sigma$} & \multicolumn{1}{c}{Max} \\
\midrule
\multicolumn{13}{l}{\emph{Equilateral triangle, 5\,m sides}} \\
\quad Centroid          & \textbf{0.256} & 0.288 & 0.782 & \textbf{0.668} & 0.037 & 0.780 & \textbf{0.102} & 0.072 & 0.276 & 0.636 & 0.034 & 0.725 \\
\quad Midpoint $A_1A_2$ & \textbf{0.248} & 0.278 & 0.759 & \textbf{0.624} & 0.061 & 0.734 & \textbf{0.826} & 1.125 & 4.177 & 0.594 & 0.035 & 0.670 \\
\quad Outside hull      & \textbf{0.256} & 0.283 & 0.849 & \textbf{0.645} & 0.073 & 0.798 & \textbf{11.465} & 22.735 & 76.604 & 0.617 & 0.048 & 0.743 \\
\addlinespace
\multicolumn{13}{l}{\emph{Equilateral triangle, 10\,m sides}} \\
\quad Centroid          & \textbf{0.250} & 0.242 & 0.812 & \textbf{0.571} & 0.122 & 0.838 & \textbf{0.272} & 0.045 & 0.391 & 0.613 & 0.049 & 0.773 \\
\quad Midpoint $A_1A_2$ & \textbf{0.248} & 0.241 & 0.722 & \textbf{0.561} & 0.107 & 0.684 & \textbf{0.070} & 0.047 & 0.179 & 0.597 & 0.034 & 0.668 \\
\quad Outside hull      & \textbf{0.247} & 0.238 & 0.732 & \textbf{0.580} & 0.099 & 0.771 & \textbf{5.443} & 1.028 & 7.653 & 0.620 & 0.038 & 0.747 \\
\bottomrule
\end{tabular}
\end{table*}

\subsection{Recovering the Anchor Geometry}\label{sec:eval-geom}
Before an observer localizes, it must reconstruct the anchor triangle from its own reception timestamps. This step depends only on time of flight between anchors and not on hyperbolic TDOA positioning, so it isolates ranging quality from geometry.
The experiments confirm this independence. The inter-anchor measurement error from active participants of the MMP-GDB protocol is constant across the campaign (mean 0.247--0.256\,m, maxima below 0.85\,m). Furthermore, the inter-anchor measurement error as calculated by passive observers is also consistent (0.561--0.668\,m), despite changes in observer placement. A passive observer therefore pays roughly a factor of two in ranging accuracy relative to an active participant, and this is regardless of where it stands. 

Post-hoc analysis of our experimental data attributes most of this gap to the processing-delay quantization described in Section~\ref{sec:hardware_testbed}. Each of the passive observer's distance estimates combines up to five of the active anchors' processing delays, versus one to three for an active anchor. Every delay term carries the up-to-8\,ns difference between the requested and applied delay. Substituting each anchor's actual delay, recovered from its own transmit timestamps, for the 8\,ms pre-configured delay reduces the standard deviation of the observer's estimates by a factor of 1.7 to 4 in every configuration (from 0.28--1.12\,m to 0.16--0.38\,m across the three pairs). What remains is a positive offset of 0.5--0.76\,m, stable across observer placements and consistent in part with uncalibrated antenna delays. The passive penalty is therefore largely a property of our prototype's delay handling rather than of passive observation itself, and applying the delay correction documented for the DW3000~\cite[§3.3]{decawaveDW3000UserManual2019}, together with antenna-delay calibration, would address the two largest contributors to the gap.

\subsection{Position Accuracy}\label{sec:eval-pos}
Unlike geometry recovery, position accuracy depends strongly on where the observer stands relative to the anchors. Once the observer has reconstructed the anchor triangle, its fix is a standard TDOA solution, and the anchor geometry as seen from the observer determines how much timing noise is amplified into position error. This amplification is captured by the geometric dilution of precision (GDOP), which is well characterized for TDOA systems~\cite{aronsonLocationErrorsTime1977,chanSimpleEfficientEstimator1994,bardTimeDifferenceArrival1999,zhangDilutionPrecisionTime2021}. GDOP is lowest inside the anchor triangle and grows rapidly outside it.

The measurements in Table~\ref{tab:ranging-results} follow this structure. Inside the formation, observers localize to a mean error of 0.102\,m and 0.272\,m at the centroid of the 5\,m and 10\,m triangles, and 0.826\,m and 0.070\,m at the midpoint of edge $A_1A_2$. Outside the hull, error rises to 5.443\,m ($\sigma = 1.028$\,m) for the 10\,m triangle and 11.465\,m ($\sigma = 22.735$\,m, maximum 76.604\,m) for the 5\,m triangle. Across all six configurations, the passive inter-anchor ranging error stays within 0.561--0.668\,m (Section~\ref{sec:eval-geom}), so the more than two orders of magnitude spread in position error comes from observer geometry rather than ranging quality. GDOP, not ranging noise, dominates SPL's position accuracy, and keeping observers within the anchor formation is the most important consideration when siting a deployment.

\subsection{Consistency Check in Benign Operation}\label{sec:eval-check}
The consistency residual behaves differently. The mean of $\max \epsilon_{i,j}$ stays between 0.594\,m and 0.636\,m across every placement, including outside the hull, where position error is largest. The residuals depend only on the observer's inter-anchor estimates, whose noise is fixed by the message structure rather than by the observer's location. The same property means the check does not flag geometry-induced error. A poor fix caused by high GDOP passes the check, because the check detects manipulated timing, not unfavorable geometry.

\subsection{Limitations of the Evaluation}\label{sec:eval-limits}
Our instrumentation carries overhead that affects security. Per-frame logging lengthens the interval between challenge and response, and longer intervals weaken the security guarantees afforded by distance-bounding primitives. A single MMP-GDB run with 128 rounds of rapid-bit exchange takes approximately 14 seconds. A deployment build without per-frame instrumentation would shorten this interval substantially, and we regard our timing results as a conservative bound rather than a performance target. Anchor roles were held fixed rather than dynamically elected, so our measurements characterize per-link behavior rather than the rotation-averaged behavior a full MMP-GDB deployment would exhibit. All testing was line-of-sight in a single indoor venue; we do not characterize multipath or non-line-of-sight conditions. Our analysis and experiments are two-dimensional. Three-dimensional localization requires at least four anchors and additional changes to the MMP-GDB protocol. Furthermore, our hardware evaluation characterizes benign operation, and detection is evaluated in simulation; testing it against attacks on hardware, including whether first-path detection resists delayed copies, is future work.

\section{Related Work}
We compare SPL with prior systems that share its structure: a few transmitting nodes and many passive receivers. We then relate SPL to prior work on secure positioning.

S-TDoA uses a sequential message structure sent from fixed anchors \textit{in known locations}~\cite{pelkaSTDoASequentialTime2016}. An unlimited number of ``tags'' can remain completely passive while using TDOA techniques to solve for their location. Similarly to our work, the system does not require any time synchronization between anchors and tags. S-TDoA has no security mechanisms. Its messages are not authenticated, and even with message authentication an adversary could delay exact copies of an authenticated message to enlarge the measured distance between tag and anchor. In SPL, the anchors verify their mutual distances by group distance bounding, and each observer checks its own estimates of these distances against the bounds that the anchors sign. This check detects the differential delays of Section~\ref{sec:delays}, which message authentication alone cannot detect.

SM-NR is structurally the most similar prior work~\cite{zhangSignalMultiplexingRangingNetwork2022}. It also partitions nodes into active (transmitting) and passive (receive-only) roles. It also derives both inter-active-node distances and differential ranges for silent nodes, and performs localization in a self-constructed relative coordinate frame without pre-surveyed positions. SPL differs in two ways. First, SM-NR provides no security guarantees. Its sequential broadcast protocol is not a distance-bounding exchange, and a compromised active node can claim arbitrary positions without detection. Second, the silent nodes of SM-NR transmit their recorded timestamps to a fusion center for joint processing, which makes them observable. In SPL, observers compute their positions locally from received signals alone and never transmit. On the other hand, SM-NR handles clock drift more rigorously than SPL and achieves minimum signal overhead ($N_a + 1$ signals for $N_a$ active nodes), which matters for large non-adversarial networks.

Several other systems keep tags passive but make different trade-offs. Chorus proposes a solution where tags remain passive and observe two concurrent messages from each active anchor~\cite{corbalanChorusUWBConcurrent2019}. Chorus requires tight synchronization between anchors such that the messages are sent at the exact same time. Corbal\'{a}n et al. propose a broadcast synchronization message or some wired backhaul connecting anchors. Synchronization adds attack surface and limits scalability. SPL requires no synchronization, because the known processing delays of the anchors take the place of a shared time base. PnPLoc removes the synchronization requirement by having anchors exchange TWR messages from predefined locations~\cite{chenPnPLocUWBBased2022}. The tag passively receives the messages to calculate its position. Chen and Dhekne use TWR as a synchronization mechanism to improve scalability and do not address security. FlexTDOA is a passive TDOA localization system that schedules its broadcasts with time-division multiple access~\cite{patruFlexTDOARobustScalable2023}. It does not add security mechanisms.

Secure positioning with distance bounding has a long history. \v{C}apkun and Hubaux introduced verifiable multilateration, in which base stations at known positions run distance bounding with a node and verify its position~\cite{capkunSecurePositioningWireless2006}. Chiang et al. combine distance bounding with simultaneous multilateration to verify a claimed location~\cite{chiangSecurePreciseLocation2009}, and Tippenhauer and \v{C}apkun build secure localization on ID-based distance bounding~\cite{tippenhauerIDBasedSecureDistance2009}. In these schemes, the node that is localized takes part in the distance-bounding exchange and therefore transmits. In SPL, only the anchors transmit, and the localized node stays silent. \v{C}apkun et al. verify locations with hidden and mobile base stations, and the security of their scheme relies on the adversary not knowing where the base stations are~\cite{capkunSecureLocationVerification2008}. SPL hides the other side: the adversary does not know where the observers are. Stocker et al. analyze the attacks on scalable UWB positioning systems based on TDOA and propose design concepts to counter them~\cite{stockerSecureScalableUWBbased2020}.

\section{Conclusion}
This paper presents SPL, a protocol that lets receive-only nodes localize themselves from the secure ranging exchange of a few active anchors. The anchors run MMP-GDB among themselves. Each passive observer timestamps the messages it overhears, recovers the inter-anchor distances, builds a relative coordinate frame, and computes its own position by TDOA. Observers never transmit, and they need no time synchronization and no surveyed infrastructure. Each observer also checks its own inter-anchor distances against the distance bounds that the anchors sign. Our analysis shows that this check detects any delay that affects the two messages of an anchor unequally. In simulation, the observer detects a 10\,ns delay on a single message with probability 0.99 at a false-alarm rate below 1\%. Delays that affect both messages of an anchor equally remain undetected. We show that an adversary who does not know where the observers are cannot use such delays to steer individual observers. Our prototype on Qorvo DWM3000 UWB hardware localizes observers inside the anchor formation with a mean error of 0.070--0.826\,m in line-of-sight operation. We leave three items to future work: evaluating attack detection on hardware, shortening the processing delay of the anchors, and extending SPL to three dimensions.

\bibliographystyle{ACM-Reference-Format}
\bibliography{references_backup}

\end{document}